\documentclass[10pt,conference]{IEEEtran} 
\IEEEoverridecommandlockouts
\usepackage{cite}
\usepackage{url}
\PassOptionsToPackage{table}{xcolor}
\usepackage{tikz}
\usepackage[most]{tcolorbox}
\usetikzlibrary{arrows.meta}
\usepackage{amsmath,amssymb,amsfonts}
\usepackage{algorithmic}
\usepackage{graphicx}
\usepackage{textcomp}
\usepackage{xcolor}
\usepackage{epigraph}
\usepackage{booktabs}
\usepackage{tabularx}
\usepackage{multirow}
\usepackage{float}
\def\BibTeX{{\rm B\kern-.05em{\sc i\kern-.025em b}\kern-.08em
    T\kern-.1667em\lower.7ex\hbox{E}\kern-.125emX}}
\begin{document}

\definecolor{themeHeader}{HTML}{2C3E50}
\definecolor{rowAlt}{HTML}{F8F9FA}
\definecolor{quoteColor}{HTML}{4A5568}

\newcommand{\analyticGroup}[3]{%
  \noindent\textbf{\textcolor{themeHeader}{\scriptsize $\blacktriangleright$ #1}}\par\vspace{0.5pt}%
  \noindent\hspace{2pt}%
  \begin{tikzpicture}[baseline=(current bounding box.center)]
    \node[
      inner xsep=4.5pt, inner ysep=1pt,
      text width=0.95\linewidth,
      font=\scriptsize\linespread{0.92}\selectfont\raggedright
    ] (box) {#3};
    \draw[themeHeader!45, line width=0.9pt] (box.north west) -- (box.south west);
  \end{tikzpicture}\par\vspace{#2}%
}

\newcommand{\stag}[2]{%
  \tikz[baseline=(S.base)]{
    \node[fill=themeHeader!8, draw=themeHeader!25, line width=0.25pt, rounded corners=1.5pt, inner xsep=2pt, inner ysep=0.8pt] (S) {\textbf{\textcolor{themeHeader}{\tiny #1}} \textcolor{black!85}{\scriptsize #2}};
  }\hspace{1.5pt}\vspace{1pt}%
}

\newtcolorbox{themeCard}[2]{
  enhanced,
  colback=white,
  colframe=themeHeader,
  colbacktitle=themeHeader,
  fonttitle=\bfseries\scriptsize,
  title={#1 \hfill {\tiny #2}},
  arc=2.5pt,
  boxrule=0.6pt,
  left=4pt, right=4pt, top=3pt, bottom=2pt,
  toptitle=1.5pt, bottomtitle=1.5pt,
  boxsep=1pt,
  titlerule=0pt,
  before skip=4pt,
  after skip=2pt
}

\newcommand{\crefbadge}[1]{%
  \tikz[baseline=(B.base)]{
    \node[fill=themeHeader!10, draw=themeHeader!35, line width=0.25pt, rounded corners=1.5pt, inner xsep=2.2pt, inner ysep=0.8pt] (B) {\textbf{\textcolor{themeHeader}{\scriptsize #1}}};
  }%
}

\newcommand{\pbadge}[1]{%
  \tikz[baseline=(P.base)]{
    \node[fill=themeHeader, text=white, rounded corners=1.5pt, inner xsep=2.5pt, inner ysep=0.8pt] (P) {\textbf{\tiny #1}};
  }%
}

\newtcolorbox{pquote}[1]{
  enhanced,
  breakable,
  colback=themeHeader!4,
  colframe=themeHeader!75,
  boxrule=0pt,
  leftrule=2.2pt,
  arc=0pt,
  outer arc=0pt,
  left=5pt, right=4pt, top=2.5pt, bottom=2.5pt,
  boxsep=0pt,
  before skip=3.5pt,
  after skip=3.5pt,
  fontupper=\normalsize\itshape\linespread{1}\selectfont\color{black!85},
  after upper={%
    \unskip\nobreak\hspace*{2pt}\hfill\mbox{%
      \tikz[baseline=(Part.base)]{
        \node[
          fill=themeHeader,
          text=white,
          rounded corners=1.5pt,
          inner xsep=2.5pt,
          inner ysep=0.7pt
        ] (Part) {\textbf{\normalsize #1}};
      }%
    }%
  }
}

\newcommand{\iquote}[3]{%
  \textit{``#1''}~\mbox{(\crefbadge{#2}, \pbadge{#3})}%
}

\author{\IEEEauthorblockN{1\textsuperscript{st} Lourdes O. Igarashi}
\IEEEauthorblockA{\textit{FACOM} \\
\textit{UFMS}\\
Campo Grande, Brazil \\
lourdes.oshiro@ufms.br}

\and

\IEEEauthorblockN{2\textsuperscript{nd} Vinicius F. Gon\c{c}alves}
\IEEEauthorblockA{\textit{FACOM} \\
\textit{UFMS}\\
Campo Grande, Brazil \\
goncalves.feitosa@ufms.br}

\and

\IEEEauthorblockN{3\textsuperscript{th} Wagner R. da Silva}
\IEEEauthorblockA{\textit{FACOM} \\
\textit{UFMS}\\
Campo Grande, Brazil \\
wagner\_r@ufms.br}

\and

\IEEEauthorblockN{4\textsuperscript{th} Patr\'{i}cia G. F. Matsubara}
\IEEEauthorblockA{\textit{FACOM} \\
\textit{UFMS}\\
Campo Grande, Brazil \\
patricia.gomes@ufms.br}
}

\title{It takes more than a good leader: What makes a software engineer great to lead?}

\maketitle

\begin{abstract}

Background: Research on leadership in software engineering has primarily investigated the characteristics and behaviors of effective leaders, devoting less attention to those they lead. Yet, leadership is a relational process in which followers actively contribute to achieving collective goals. Understanding what leaders value in followers can therefore broaden our understanding of software team dynamics.

Objective: This study investigates the behaviors that make a software engineer great to lead, from the perspective of leaders.

Method: We interviewed 21 people in leadership positions in software engineering teams and conducted an inductive, reflexive thematic analysis to understand which follower behaviors they valued.

Results: Our analysis yielded four overarching themes concerning followers' relationships with their own work, other people, uncomfortable situations, and the business and organization. For instance, they value software engineers who work autonomously and take initiative but know when to seek help, challenge decisions, or explore alternatives at different stages of software development; who speak up but remain open to others' perspectives and collaborate across interdependent specialties to enable collective delivery.

Conclusions: Being great to lead requires neither blind compliance nor unrestricted autonomy, but the judgment to navigate individual responsibilities and collective goals. Our findings shift attention from leaders to followers in software engineering leadership research. They can help followers reflect on their behaviors and professional growth, help leaders clarify their expectations and support their teams, and inform software engineering education by extending leadership discussions to followers' roles and contributions.

\end{abstract}


\section{Introduction}
\label{sec:intro}

There are no leaders without followers, i.e., without people willing to engage in following behaviors \cite{uhl-bien_followership_2014}. Yet, while there are books on what good leaders look like, the literature on profiles of great followers is scarce \cite{riggio_why_2023}. This might be explained by ``the romance of leadership'' \cite{riggio_why_2023}: a romanticized, heroic view of what leaders are able to accomplish and their impact on organizational or societal outcomes \cite{meindl_romance_1985}. This romance places leaders at the center of group processes \cite{riggio_why_2023}. Such a leader-centric perspective may also help explain why the term ``follower'' can carry a negative connotation \cite{uhl-bien_followership_2014}.

Against this backdrop, it is perhaps unsurprising that followership emerged as a distinct field of research only after research on leadership was well established \cite{oc_study_2023}. Still, that emergence is an achievement in itself. It acknowledges that focusing on followers can broaden our understanding of organizational phenomena. For instance, bringing followers into the equation allows us to examine their active contribution to organizational processes, including the possibility that followers' traits and behaviors may be antecedents to leaders' attitudes and behaviors \cite{uhl-bien_followership_2014}. 

This historical imbalance between leadership and followership research is also reflected in Software Engineering (SE). Despite existing research on what makes a great software engineer \cite{li_what_2020}, to the best of our knowledge, there are no studies explicitly investigating what makes software engineers great to lead\footnote{We complemented our previous knowledge on the topic with a preliminary search in Scopus, which is detailed in our supplementary material \cite{anonymous_supplementary_2026}.}. Research on leaders, on the other hand, has been gaining traction. Previous studies have investigated what makes great managers of software engineers \cite{kalliamvakou_what_2019}. Others have investigated agile settings, examining informal leaders, i.e., people who lead without necessarily holding a formal leadership role \cite{tabassum_exploring_2024, gren_what_2022}; or even comparing the different perspectives of leaders and non-leaders \cite{araujo_views_2024}. While these studies broaden our understanding of leadership and great software engineers, they do not explicitly investigate software engineers as followers and the contributions they make to team dynamics in this position. To address this gap, we seek to understand what characterizes software engineers who are perceived as great to lead. Accordingly, we pose the following research question:

\begin{tcolorbox}[colback=gray!5!white,colframe=gray!75!black,title=Research question:]
  What makes a software engineer great to lead?
\end{tcolorbox}

To answer this question, we interviewed 21 people in leadership positions in SE teams. While interviewing leaders may seem at odds with our call for a followership perspective, in our study, leaders serve as informants rather than the primary object of investigation. Our focus is on understanding the behaviors they value in followers and that facilitate their own work towards goal attainment in SE activities.

We applied inductive, reflexive thematic analysis \cite{braun_using_2006} to identify recurring patterns in these behaviors. We focused on follower behaviors, i.e., ``behaviors enacted from the standpoint of a follower role or in the act of following.'' \cite{uhl-bien_followership_2014}, rather than followers' characteristics or the outcomes of their actions. The analysis resulted in four overarching themes concerning how followers relate to their own work as software engineers, to other people, to uncomfortable situations, and to the business and organization.

Our work makes an empirical contribution to SE by providing an account of the follower behaviors valued by leaders of SE teams, including the nuances and tensions underlying their expectations. It also makes a conceptual contribution by organizing these behaviors through a followership lens and relating them to existing research, offering a domain-specific conceptualization of effective followership in SE. Next, we discuss background and related work.

\section{Background and Related Work}
\label{sec:related}

\subsection{Leadership research in Software Engineering}
\label{subsec:leadershipInSE}

Research about leadership has been gaining traction in SE, especially in the agile context. One previous study investigated characteristics and behaviors of great managers of software engineers \cite{kalliamvakou_what_2019}. At the individual level, for instance, they enable autonomy, support experimentation, and grow talent. At the team/organizational level, great managers work to build the team culture and guide the team, inspiring and maintaining a positive work environment. In this work, the leader is the focus, and there is no word about followers' behaviors.

Tabassum et al. \cite{tabassum_exploring_2024} explored something similar in agile settings, but focusing on emergent leaders. As an example, the results show that these leaders influence other team members through their personality, technical skills, and social circles. They also exhibit a supportive leadership style, showing empathy, patience, and consideration to colleagues. They coach team members and act as bridges between different units. Again, the focus is on leaders' styles, characteristics, and actions that end up making them emerge as leaders.

Some studies on leadership in SE, however, bring a bit of the followers to the foreground. Gren and Ralph \cite{gren_what_2022} explored the nature of leadership in agile settings, but now from the perspective of people who identify themselves as agile leaders. They found that effective agile leadership involves dynamically shared team leadership, acknowledging that non-leaders might lead too. For this to happen, leaders must let team members lead, but team members must also take initiative and responsibility. This reveals that leaders' efforts must meet a willing person. Apart from this result, other findings from this study are still leader-centered. 

Araújo et al. \cite{araujo_views_2024} explored leadership in agile assuming upfront that it is shared between leaders and team members. The authors confront the different perspectives of leaders and non-leaders, which brings the perspective of followers to attention to some degree. They found that, for both groups, leadership is shared based on team tenure and the technical experience of non-leaders. Leaders also consider the non-leader's aptitude, such as sense of responsibility and commitment, when deciding who to assign leadership activities. Non-leaders consider that team size plays an important role in decisions about granting leadership to non-leaders.

In summary, research on leadership in SE is mostly focused on leaders. Although there are studies that acknowledge the impact of non-leaders in leadership processes and team dynamics, such as \cite{gren_what_2022} and \cite{araujo_views_2024}, none adopt a focus on the behaviors of software engineers that make them easy to lead. Without this, the understanding of leadership and team dynamics is incomplete, as attempts to lead other people usually require them to accept being led and act accordingly. Therefore, we turn to followership research.

\subsection{Followership Research}
\label{subsec:followership}

Followership is the study of ``the \textit{nature and impact} of followers and \textit{following} in the leadership process'' \cite[p. 89, emphasis added]{uhl-bien_followership_2014}. In their Formal Theory of Followership, Uhl-Bien et al. \cite{uhl-bien_followership_2014} propose two perspectives to true followership research. One of them is a role-based perspective, which sees followership as a role played by people who might or not be in a formal follower position. This approach reverses the lens of leadership research. Instead of investigating how leaders influence the followers' attitudes, behavior, and outcomes, such approaches investigate how followers influence a leader's attitudes, behavior, and outcomes. Another perspective is the constructionist one, which sees followership as a co-creation relational process, combining acts of leading and following. It emphasizes following behaviors, instead of a follower's role. It acknowledges that, for instance, managers might exhibit following behaviors in some situations.

Currently, we found\footnote{In the exploratory search we mentioned in Section \ref{sec:intro}.} only one study with a more explicit interest in followers in SE. Ahmad et al. \cite{ahmad_linking_2021} found that followers' proactive personality acts as a moderator between ethical leadership and innovative work behavior among employees of software development companies. In this case, the behavior in focus is not directly related to the leadership process, as expected from followership research per the definition that opens this section, but at least followers gain some attention.

More recent empirical research on followership in general concentrates on the role-based perspective \cite{ribbat_empirical_2024}, as our study also does. We focus on followers' behaviors from the perspective of people in formal leader roles. Role-based approaches run the risk of focusing too much on the static views of leaders and followers, with little attention to the contextualized and negotiated dynamics of the leader/follower relation \cite{uhl-bien_toward_2026}. However, they are an entry point in research to pivot from leadership to followership\cite{uhl-bien_toward_2026}. Given that there are not many studies on followers in SE, it sounds justifiable to understand static views first to move to more dynamic relationships later.

\section{Methodology}
\label{sec:methodology}

To investigate what makes a software engineer great to lead, we conducted a qualitative interview-based study with leaders in SE teams. The interviews explored the behaviors that leaders valued in their team members. We analyzed their accounts using inductive and reflexive thematic analysis \cite{braun_using_2006}. 

\subsection{Data collection}
We recruited participants through convenience and snowball sampling, using e-mail, LinkedIn, and WhatsApp. To be eligible, participants had to hold a leadership role in a software engineering team. Initial recruitment was based on the research team's professional network. We then asked interviewees to recommend other eligible leaders, including those whose perspectives on leadership differed from their own. We sought to include leaders with different profiles and professional experiences. Table~\ref{tab:participants} presents a summary of the characteristics of the 21 participants whose interviews we analyzed. The demographic information of individual participants is provided as part of the supplementary material \cite{anonymous_supplementary_2026}.

\begin{table}[!htbp]
\caption{Participant characteristics (N = 21)}
\label{tab:participants}
\centering
\renewcommand{\arraystretch}{1.15} %
\setlength{\tabcolsep}{3pt}

\begin{tabular}[t]{@{} p{0.43\columnwidth} r @{}}
\hline
\textbf{Characteristic} & \textbf{N} \\
\hline
\multicolumn{2}{@{}l}{\textbf{Gender}} \\
\hspace{5pt}Men & 16 \\
\hspace{5pt}Women & 5 \\
\hline
\multicolumn{2}{@{}l}{\textbf{Age}} \\
\hspace{5pt}18--29 years & 7 \\
\hspace{5pt}30--49 years & 13 \\
\hspace{5pt}50 years or older & 1 \\
\hline
\multicolumn{2}{@{}l}{\textbf{Professional exp.}} \\
\hspace{5pt}Less than 5 years & 3 \\
\hspace{5pt}5--10 years & 6 \\
\hspace{5pt}11--20 years & 9 \\
\hspace{5pt}More than 20 years & 3 \\
\hline
\multicolumn{2}{@{}l}{\textbf{Leadership exp.}} \\
\hspace{5pt}Less than 5 years & 8 \\
\hspace{5pt}5 years or more & 13 \\
\hline
\multicolumn{2}{@{}l}{\textbf{Work model}} \\
\hspace{5pt}Remote & 10 \\
\hspace{5pt}Hybrid & 11 \\
\hspace{5pt}In person & 3 \\
\hline
\end{tabular}%
\hfill%
\begin{tabular}[t]{@{} p{0.43\columnwidth} r @{}}
\hline
\textbf{Characteristic} & \textbf{N} \\
\hline
\multicolumn{2}{@{}l}{\textbf{Position in the org.}} \\
\hspace{5pt}Direct leader & 14 \\
\hspace{5pt}Leader of leaders & 9 \\  %
\hline
\multicolumn{2}{@{}l}{\textbf{Team size}} \\
\hspace{5pt}Fewer than 5 people & 3 \\
\hspace{5pt}5 people or more & 18 \\
\hline
\multicolumn{2}{@{}l}{\textbf{Leadership role}} \\
\hspace{5pt}Project manager & 11 \\
\hspace{5pt}Technical leader & 8 \\
\hspace{5pt}Director or executive & 4 \\
\hline
\multicolumn{2}{@{}l}{\textbf{Organization type}} \\
\hspace{5pt}Large company & 13 \\
\hspace{5pt}SME & 7 \\
\hspace{5pt}Startup & 2 \\
\hspace{5pt}R\&D project & 2 \\
\hline
\multicolumn{2}{@{}l}{\textbf{Team context}} \\
\hspace{5pt}Regional & 6 \\
\hspace{5pt}National & 8 \\
\hspace{5pt}International & 7 \\
\hline
\end{tabular}

\par\smallskip
\footnotesize
Participants could report more than one work model, position in the organization, leadership role, or organization type.
\end{table}

We conducted individual, online semi-structured interviews online. One to three researchers participated in each interview. A research ethics committee approved the study. Before each interview, we informed participants about the study’s objective and obtained their consent to participate and record the conversation. We transcribed them with the assistance of an AI tool and manually reviewed and anonymized the transcripts.

The interview guide addressed the team structure and the participant’s role, as well as behaviors that made leadership easier or more challenging. For example, we asked: ``Think about the best team member you have ever worked with. What specific behaviors or attitudes did this person have that made your job as a leader easier?'' We then invited the participants to describe the situations in which they observed these behaviors. We also explored situations that involved disagreements, potential mistakes, changes in leaders’ decisions, and pressure. We conducted the interviews in either Portuguese or English. Given the potentially negative connotations of the term ``follower'' in English \cite{uhl-bien_followership_2014}, we framed our questions around what makes someone easy to lead. In Portuguese, we also used the term ``liderado'' (someone who is led), which does not necessarily imply submissiveness. Throughout this paper, we use ``follower'' in this sense.

We conducted the first interview as a pilot to assess the clarity and relevance of the interview questions and refine the guide. As data collection progressed, additional questions were introduced to explore topics identified as potentially relevant in earlier interviews. Some of these questions addressed broader aspects of participants' leadership experiences and organizational contexts. In this paper, we focused on interview excerpts relevant to our research question. The final version of the interview guide is in the supplementary material \cite{anonymous_supplementary_2026}. 

\subsection{Data analysis}
After the first three interviews, the research team conducted a preliminary joint analysis to reflect on whether the interview guide needed refinement and identify the major topics that participants brought to their answers. We used inductive and reflexive thematic analysis \cite{braun_using_2006} to identify the behaviors that leaders valued in their team members.

Two researchers independently coded each transcript. Next, they met to compare their interpretations and discuss the codes, thus developing a shared understanding of the data. The researchers then examined the relationships between the codes and developed four themes. A third researcher reviewed all the themes, subthemes, and corresponding quotations to assess the thematic structure and ensure that they were grounded in data. This led to further refinement of the analysis. No new codes or themes relevant to the research question emerged after the 10th interview. We still decided to proceed with data collection with more interviewees to ensure data saturation \cite{saunders_saturation_2018}. The decision to end data collection considered the limited additional insights expected from further interviews.

After the analysis, we presented the results to two software team leaders: one who had participated in the interviews and one who was not part of the sample. We asked if the themes and subthemes resonated with their experience, allowing them to make suggestions. The discussion did not result in changes to the themes, subthemes, or interpretations.

\section{Results}
\label{sec:results}

\begin{figure}[htbp]
    \centering
    \includegraphics[
        width=\columnwidth,
        height=0.70\textheight,
        keepaspectratio
    ]{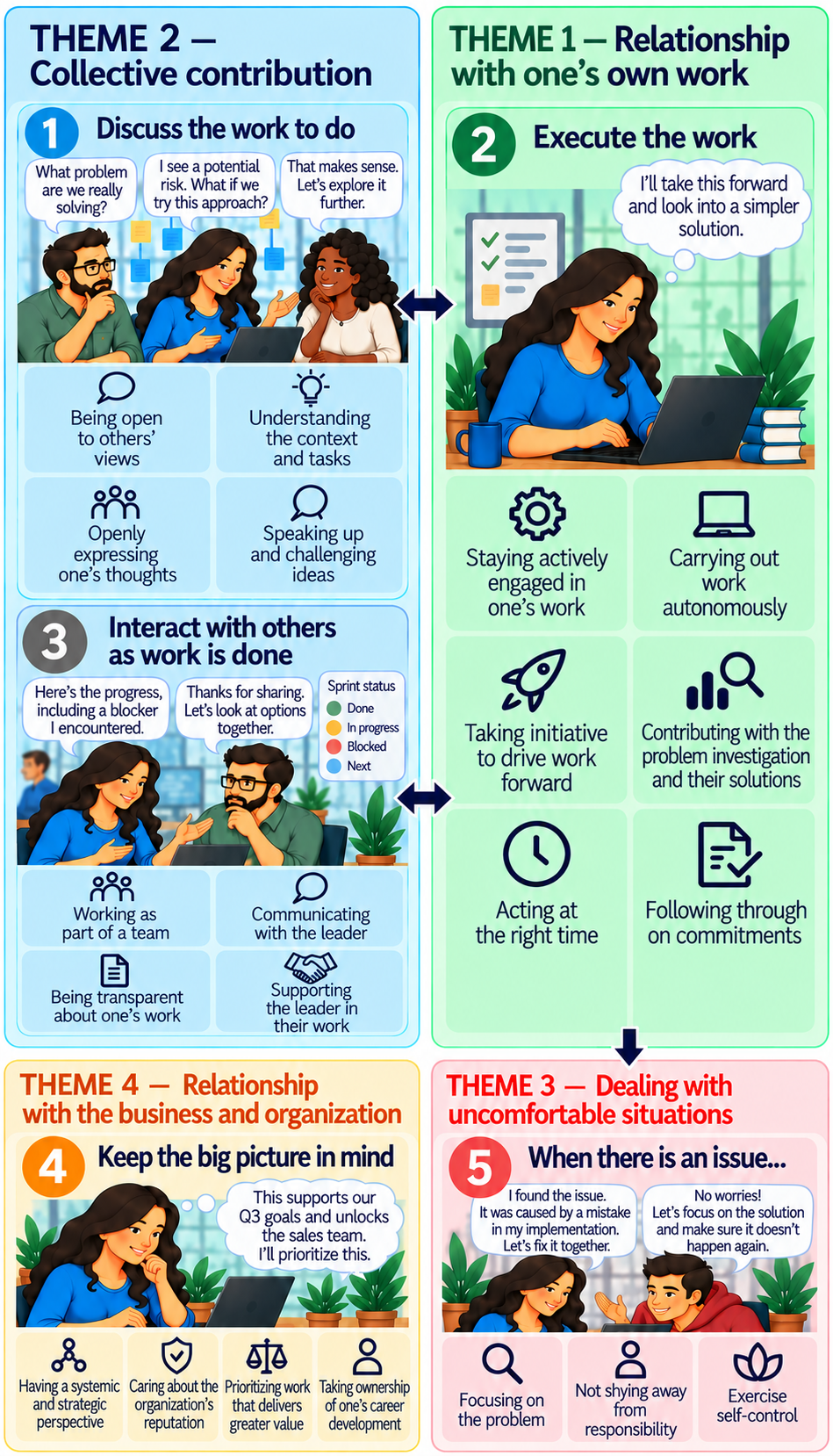}
    \caption{Overview of the four themes, subthemes within each theme, and examples of
    follower behaviors in SE.}
    \label{fig:compacto}
\end{figure}

We developed four overarching themes that characterize the behaviors leaders valued in software engineers they considered great to lead: \textit{Relationship with One´s Own work}, \textit{Collective Contribution}, \textit{Dealing with Uncomfortable Situations}, and \textit{Relationship with Business and Organization}. Figure~\ref{fig:compacto} connects the four themes through illustrative situations showing how the behaviors described by leaders can manifest in everyday SE work. The situations represented in the figure do not represent a fixed sequence but illustrate how the four themes intersect as engineers move between individual tasks, collaboration, and organizational concerns. Figure \ref{fig:compacto} also presents the subthemes in each theme. In the following subsections, we develop each theme, using interview excerpts to substantiate the patterns of meaning identified in our analysis.

Within each theme, we distinguish between subthemes and subsubthemes. Subthemes articulate the broader patterns of meaning developed within a theme, while subsubthemes describe more specific expressions of these patterns in the behavior and expectations. For example, the subtheme \textit{Acting at the right time} brings together four subsubthemes: asking for help, disagreeing, debating, and exploring alternatives. They all revolve around a shared concern with when and under what circumstances these actions are considered appropriate. Due to space restrictions, in this paper we describe the themes and subthemes. All subsubthemes, however, can be found in our supplementary material \cite{anonymous_supplementary_2026}.  

\subsection{Relationship with one's own work}
\label{sec:theme1}

This theme concerns how followers take responsibility for carrying their own work forward. Leaders valued engineers who could act independently, investigate problems, and take initiative, while also judging when to seek help, continue exploring, or commit to a course of action. These expectations connect the way engineers approach their tasks with the judgment and commitment they bring to completing them.

\subsubsection{Staying actively engaged in one's work}

Great followers show genuine interest in their work and a desire to contribute beyond merely completing assigned tasks. They care about what they are working on, see value in their contributions, and remain engaged and motivated. P21 distinguished completing assigned work from being interested in contributing:

\begin{pquote}{P21}
``You can quickly tell the people who just want to do their jobs from those who want to contribute, who really want to solve a problem because they genuinely like what they're doing.''
\end{pquote}

\subsubsection{Carrying out work autonomously}

Beyond staying engaged and willing to contribute, great followers take responsibility for assigned tasks and carry them through from start to finish with little intervention from their leaders. They understand what needs to be done without requiring detailed instructions, make decisions within their scope of responsibility, and independently seek ways to overcome obstacles while maintaining the quality of their work. P13 described this in the context of the evolution of a good follower:
\begin{pquote}{P13}
``She moved from a more execution-oriented profile [...] to being able to deal with the ambiguity of taking on something that wasn't necessarily fully defined.''
\end{pquote}

P18 puts this in terms of how little needed to be said at the outset:

\begin{pquote}{P18}
``And I can give him very brief descriptions. I don't need to sit down and have a 30-minute discussion on how to do a thing. He'll just pick it up and do it and get it done.''
\end{pquote}

\subsubsection{Taking initiative to drive work forward}

Great followers, however, do more than work independently on their assigned tasks. Another distinctive behavior is taking the initiative to move work forward without waiting to be asked. They identify what needs to be done, take on tasks, and proactively offer help where needed. Rather than merely reporting problems, they seek ways to address them and bring potential solutions to the table. They also look for opportunities to improve their own work or their teams, often contributing beyond what was initially expected of them. P18 described a team member who took action on unresolved bugs without waiting to be asked:

\begin{pquote}{P18}
``They look at bugs that haven't been triaged or dispositioned yet. [...] They start looking at things, pull things in and just start working on it without causing a fuss. That's huge.''
\end{pquote}

P4 exemplifies how a great follower goes an extra mile:

\begin{pquote}{P4}
``He broke that enormous system into microservices and looked for new facial-recognition algorithms. [...] He made several improvements he didn't have to make; they weren't in his scope, but they helped us a lot.''
\end{pquote}

\subsubsection{Contributing to investigating problems and solutions}

Moreover, software engineers who are great followers are curious and take responsibility for investigating problems and finding solutions. They explore alternatives, bring new ideas to the table, and are willing to step outside their comfort zone to tackle unfamiliar challenges. They combine creativity with pragmatism, sometimes proposing solutions that others have not considered, while recognizing that simpler solutions may be more appropriate. They approach problem-solving as engineers, considering trade-offs and being able to articulate and defend their ideas. P21 described the gain for the leader:

\begin{pquote}{P21}
``I have some team members who have always proposed things I couldn't see. I had one solution in mind, and sometimes people came up with other ways of thinking that solved the problem much more easily.''
\end{pquote}

P17 mentions the capacity to reason about trade-offs:

\begin{pquote}{P17}
``Usually, it's a trade-off, a matter of finding the right balance. So, well, this approach is faster, but, I don't know, it can handle fewer users. You know? That other one is faster, but it's less secure. There's a security risk, right? [...] So, I like it when people speak up, but I also want us to discuss the trade-offs, you know?''
\end{pquote}

\subsubsection{Acting at the right time}

While leaders value followers who contribute to problem investigation and their solutions, they also consider that great followers know when to act. Therefore, great followers know when to ask for help, disagree, debate, and explore alternatives, but also when to move forward. They raise questions and concerns early enough to make a difference, while recognizing when further discussion or investigation may no longer be productive or may compromise delivery. They understand that timing matters, as software ultimately has to be delivered, even if imperfect. P19 contrasted engineers who knew when to ask with those who waited until the task was almost due:

\begin{pquote}{P19}
``Who knows when to ask for help, rather than waiting until 15 minutes before the task is due, you know?''
\end{pquote}

P19 expected engineers to anticipate problems and raise objections if needed, but at the right moment:

\begin{pquote}{P19}
``More than how you say it, timing matters, you know? [...] If someone disagrees at the end of the sprint, saying, `I didn't want to do it this way,' that's different from when we present the project design and they say, `Look, we could try this other solution. I think it might be better.'\,''
\end{pquote}

\subsubsection{Following through on commitments}

Great followers honor their commitments and follow through on what they have agreed to do. When they take on a task, they can be relied upon to complete it. They also remain committed to decisions made by their leaders or teams, even when they personally disagree with them. They may question and debate a decision beforehand, but once it has been made, they commit to carrying it out rather than withdrawing their support or refusing to contribute. P10 described this commitment in the context of disagreement:

\begin{pquote}{P10}
``Disagree but commit, right? You disagree, but you carry it out. Disagreements are normal; they're going to happen on technical, product, and people-related issues.''
\end{pquote}

\subsection{Collective contribution}
\label{sec:theme2}

Another theme in our data relates to interaction with others. Leaders valued engineers who supported colleagues and leaders, shared knowledge, communicated openly, and engaged with different perspectives. Their accounts suggest that collective contribution to interdependent work involves both expressing one's own views and responding constructively to others. It also requires making work visible so that leaders can coordinate their actions and make informed decisions. 

\subsubsection{Being open to others' views}

Great followers are open to others' views and perspectives. They listen to what others have to say, consider different opinions and alternatives, and are willing to reconsider their own ideas. They can receive criticism and feedback without becoming defensive, reflecting on what they hear and acting on it when appropriate. They are also willing to accept help from others. P5 emphasizes the importance of listening to others:

\begin{pquote}{P5}
``I like working with highly technical people, but they need to be willing to listen, think beyond their technical expertise, and understand others.''
\end{pquote}

For P7, openness did not mean immediately accepting every suggestion. The leader valued a team member's willingness to consider and investigate the feedback:

\begin{pquote}{P7}
``I say, `This isn't the best data visualization for this; there are others.' [...] What I expect is, `Okay, I'll look into it.' That willingness to look into it is the main thing.''
\end{pquote}

\subsubsection{Understanding the context and tasks}

Great followers understand the context in which they work and what is expected of them. They ask questions to clarify their responsibilities, the direction of their work, and how their tasks fit into broader goals. They can also read the room, recognizing the expectations and sensitivities of different people and situations, and adjust their behavior accordingly. P2 described this as:

\begin{pquote}{P2}
``They make sure they understand the high-level direction and expectations, and they know how to ask the right questions to get those answers.''
\end{pquote}

\subsubsection{Openly expressing one's thoughts}

More than just listening and understanding others, great followers speak up. They openly express their thoughts, feelings, and ideas, communicating clearly and directly so that others can understand their perspectives and reasoning. They are willing to admit when they do not understand something or do not know how to proceed, seeking clarification, and requesting help when needed. This does not mean they need to be extroverted or talkative, but that they communicate what others need to know rather than leaving them guessing. P19 highlighted the importance of speaking when something was unclear:

\begin{pquote}{P19}
``Saying, `I didn't understand the plan, the task, what this will deliver to the client, or the feature as a whole.' That was a great characteristic of the best people I've worked with.''
\end{pquote}

Clarity also mattered when explaining a technical approach. P17 valued engineers who could articulate their reasoning because it made it easier for the leader to participate:

\begin{pquote}{P17}
``I value it when someone can structure what they're thinking and say it out loud, including their approach. It makes it much easier for me to intervene, help, or ask questions.''
\end{pquote}

\subsubsection{Speaking up and challenging ideas}

One thing is to express one's thoughts, another is to have the courage to challenge what others think or say. Great followers do not simply accept ideas or decisions without questioning them. They ask questions, critically examine proposals, express disagreements, and engage in discussions when they believe something could be done differently or better. They are willing to challenge their leaders and colleagues rather than remain silent. At the same time, they know how to disagree constructively, explaining the reasoning behind their views, considering alternatives and trade-offs, and avoiding unnecessary conflict. They choose appropriate channels for raising concerns or providing feedback, keeping disagreements focused on the issues rather than making them personal. P18 described a team member's willingness to challenge their ideas as something positive:

\begin{pquote}{P18}
``He also pushes back on me a lot too, which is a good thing. [...] He will actually stand up and say, `Hey, that sounds a little wonky. I don't think we should do it that way.'\,''
\end{pquote}

However, leaders also valued \textit{how} followers raised disagreements. They valued arguments supported by reasons and trade-offs, and they expected people to focus on the issue rather than make the disagreement personal. P17 distinguished constructive disagreement from objecting without explaining the reasoning:

\begin{pquote}{P17}
``Disagreeing just for the sake of disagreeing doesn't work. [...] What are the trade-offs we're discussing? One approach is faster but can handle fewer users.''
\end{pquote}

\subsubsection{Working as part of a team}

Great followers work well with others, both within their own teams and across teams. They recognize that individual performance is not enough if it comes at the expense of teamwork. They share knowledge, support colleagues, and help others overcome challenges. They can also positively influence those around them, encouraging collaboration and contributing to a better team environment. In their interactions, they demonstrate respect and empathy, value different perspectives, and treat people fairly regardless of their differences. P17 valued followers who help colleagues:

\begin{pquote}{P17}
``I really like seeing people help each other even when, according to the company's metrics, helping a colleague may not seem rational. [...] Nobody is looking at their performance at that moment.''
\end{pquote}

The accounts also distinguished individual performance from collective delivery. P5 emphasized bringing others along:

\begin{pquote}{P5}
``It's not `I deliver,' but `we deliver.' That person brings others along, gets everyone on board to make the delivery happen.''
\end{pquote}

\subsubsection{Communicating with the leader}

Great followers not only know how to play in a team. They also communicate openly with the team leader. They share ideas, discuss possible approaches, and seek their leaders' input when needed. They negotiate demands, clarifying what needs to be delivered, by when, and under what conditions, rather than simply accepting requests without discussion. They are also comfortable giving feedback to their leaders, including pointing out mistakes and suggesting improvements. P2 described how good followers keep the leader in the loop:

\begin{pquote}{P2}
``He called a meeting with me to ask, 'I'm thinking of approaching it this way. Does that make sense?' [...] He keeps me in that loop.'\,''
\end{pquote}

Communication with the leader also involves giving them feedback, as P16 recalled:

\begin{pquote}{P16}
``One follower told me I was staying too close to him because of some delays. He asked me to step back and give him more space, so I gave him more freedom.''
\end{pquote}

\subsubsection{Being transparent about one's work}

A more specific aspect regarding communication with the leader is that great followers are transparent and realistic about their work. They proactively keep their leaders informed about the status, progress, and outcomes of their tasks, without waiting to be asked. They share relevant information that helps their leaders understand what is happening and make informed decisions. They communicate difficulties, blockers, and potential delays early enough for their leaders to respond and adjust plans when needed. Even under pressure, they provide honest and realistic assessments of what has been accomplished, what remains to be done, and what can reasonably be delivered, rather than offering overly optimistic updates to reassure their leaders. P17 described the value of receiving updates:

\begin{pquote}{P17}
``They give visibility into progress and difficulties, or simply say, `Folks, this is going to be delayed until next week.' I don't have to chase them when the deadline has passed.''
\end{pquote}

Leaders also expected realistic accounts of progress, particularly under pressure. P6 described how vague reassurance made it difficult to understand the actual state of the work:

\begin{pquote}{P6}
``One of the most harmful things was hearing, `We're almost done.' Almost done when? That could mean half an hour or two days. I need people to be transparent about where we really stand.''
\end{pquote}

\subsubsection{Supporting the leader in their work}

Beyond communicating well with their leaders, great followers go an extra mile and support their work. They trust their leaders and seek to understand the reasoning behind their decisions, including the constraints and pressures they face, even when they disagree. They also help share their leaders' workload, taking on responsibilities and supporting other team members. P18 described the value of sharing the work of bringing new people up to speed:

\begin{pquote}{P18}
``So just helping me split that burden a bit, because it is hard to have new team members come in and you have to bring them up to speed. [...] Having someone else to do that with is another invaluable trait.''
\end{pquote}

Supporting the leader also involved seeking to understand the reasoning behind decisions. P13 expected followers to consider why a leader made a decision, as this is also a form of support:

\begin{pquote}{P13}
``The follower's first step is to understand why the leader is making that decision, or why they might be making a decision the follower thinks is wrong.''
\end{pquote}

\subsection{Dealing with uncomfortable situations}
\label{sec:theme3}

This theme concerns how followers respond to problems, mistakes, pressure, and changes in their work. Leaders valued engineers who focused on resolving problems, took responsibility, and maintained a constructive attitude when circumstances became difficult.

\subsubsection{Focusing on the problem}

When facing problems or pressure, great followers focus on addressing the situation rather than assigning blame or making excuses. They prioritize taking action to resolve or mitigate the immediate problem, even if a temporary solution is needed. Once the situation is under control, they seek to understand what went wrong, learn from mistakes, and prevent similar problems from happening again. P17 described the importance of solving the problem first and learning from it afterward:

\begin{pquote}{P17}
``I don't want them blaming anyone. Everyone makes mistakes. I expect the focus to be on solving the problem and, afterward, learning from it so we don't repeat it.''
\end{pquote}

\subsubsection{Not shying away from responsibility}

Great followers recognize that errors are inevitable and are willing to acknowledge and take responsibility for their own mistakes. They openly admit when they have made an error rather than denying or concealing it. They also recognize their shared responsibility for problems affecting their teams, rather than distancing themselves from problems simply because someone else caused them. P2 explained how openly acknowledging mistakes can help the team address them:

\begin{pquote}{P2}
``They admit mistakes, recognize mistakes they've made, and work with the team to resolve them. They're open about it, and that makes others comfortable talking about their own mistakes.''
\end{pquote}

\subsubsection{Exercising self-control}

Great followers remain calm and manage their emotional reactions rather than becoming overwhelmed or spreading their stress to others, when facing problems or pressure. They recognize that pressure is sometimes unavoidable and maintain their engagement and commitment even when circumstances become difficult. Rather than withdrawing, they remain focused on what needs to be done and maintain a constructive attitude toward overcoming the challenges they face. P10 described how followers can respond constructively to pressure:

\begin{pquote}{P10}
``It's about understanding what's causing the pressure and prioritizing the next actions to reduce it. [...] Take a breath, put the ball on the ground, and think about a strategy to turn things around.''
\end{pquote}

\subsection{Relationship with the business and organization}
\label{sec:theme4}

This theme concerns how followers relate their work and professional development to the broader business and organizational context. Leaders valued engineers who understood organizational priorities, considered the value of their work, cared about the organization's commitments, and took responsibility for their own career development.

\subsubsection{Taking ownership of one's career development}

Great followers take responsibility for their own career development. They reflect on their skills and identify areas for improvement, seek opportunities to learn and grow, and take initiative in pursuing their career goals. Rather than relying entirely on their leaders to determine their next steps, they actively shape their own professional development while recognizing that leaders can support them along the way. P10 emphasized that:

\begin{pquote}{P10}
``They take ownership of their own career. They know they're responsible for it; they don't wait for their leader to tell them what their next career step should be.''
\end{pquote}

\subsubsection{Prioritizing work that delivers greater value}

Great followers understand what matters to the business and use this understanding to prioritize their work. They recognize that not all tasks deliver the same value and make deliberate choices about where to invest their time and effort, even when this means setting aside other worthwhile activities. They balance technical considerations with business needs, recognizing when trade-offs are necessary to deliver greater value to the organization. P14 described a team member who considered the value of technical work to the company:

\begin{pquote}{P14}
``He didn't let too much time be spent on things that don't generate direct value for the company, even if they're good from a technical perspective.''
\end{pquote}

\subsubsection{Caring about the organization's reputation}

Great followers care about their organization's reputation and take its commitments seriously. They recognize that their work can affect how the organization is perceived by others and are willing to go beyond their usual responsibilities when important commitments are at stake. In critical situations, they may make personal sacrifices to help ensure that the organization delivers on its promises and maintains its reputation. P21 recalled how concern for the company and its image influenced the team's response to a tight deadline:

\begin{pquote}{P21}
``People cared about the product, the company, and the image we were building. [...] When the deadline was tight, many made sacrifices to get things done.''
\end{pquote}

\subsubsection{Having a systemic and strategic perspective}

Great followers look beyond their immediate tasks and technical responsibilities to understand the broader business and organizational context. They seek to understand how their work connects to organizational goals, processes, products, and other areas of the business. This broader perspective helps them recognize dependencies, anticipate the implications of their work, and identify problems or opportunities for improvement that might otherwise go unnoticed. P14 described a team member whose understanding of connections across the company helped improve processes:

\begin{pquote}{P14}
``He could connect things and take a critical view of processes, helping us improve them. His connected view of the company helped us act more systemically across the technology areas.''
\end{pquote}

\section{Discussion}

In this section, we discuss our findings from different perspectives, drawing connections with existing literature. We mention subthemes and subsubthemes (as in our supplementary material) in bold, to facilitate the identification of our findings. We begin in Section \ref{subsec:NotEnough} by examining how software team leaders value follower behaviors already recognized in the followership literature. In Section \ref{subsec:LikeOthers}, we turn to behaviors that are particularly relevant to the SE context. Next, in Section \ref{subsec:impact}, we discuss how our findings complement existing research on great managers of software engineers, arguing that effective leadership also depends on effective followership. Finally, in Section \ref{subsec:implications}, we explore the implications of our findings for SE practice, education, and research.

\subsection{Is being a great software engineer enough?}
\label{subsec:NotEnough}

Great software engineers distinguish themselves from ordinary ones by being competent coders, maximizing the current value of their work, practicing informed decision-making, enabling others to make decisions effectively, and continuously learning \cite{li_what_2020}. Our findings suggest that being great to lead substantially overlaps with these behaviors of great software engineers (which we present in italics in the next paragraphs). For instance, leaders value software engineers who \textbf{prioritize work that delivers greater value}, \textbf{consider trade-offs}, and \textbf{act at the right time}. These behaviors can all be associated with \textit{maximizing the current value of one's work}. Leaders also expect great followers to \textit{practice informed decision-making} by \textbf{exploring alternative solutions} and \textbf{seeking help and clarification} when needed. Similarly, they value those who \textit{enable others to make decisions effectively}, by proactively \textbf{reporting status and progress}, \textbf{acting realistically under pressure}. Finally, leaders appreciate software engineers who \textbf{step outside their comfort zone}, including by learning new technologies, which resonates with \textit{continuous learning}.

Interestingly, our findings do not explicitly emphasize \textit{being a competent coder}, although it is an essential characteristic of great software engineers \cite{li_what_2020}. This characteristic involves paying attention to coding details and being mentally capable of handling complexity \cite{li_what_2020}. In our findings, aspects of technical competence appear to be embedded across accounts of \textbf{handling tasks independently} and \textbf{contributing with the problem investigation and their solutions}, rather than emerging as a distinct theme.

However, our findings also suggest that being a great software engineer, particularly in terms of technical excellence, is not enough to make someone great to lead. Leaders value behaviors that are explicitly discussed in the followership literature, including obedience, proactive behaviors, influence tactics, and resistance \cite{uhl-bien_followership_2014}. For instance, there are moments when leaders appreciate software engineers who \textbf{follow through on decisions even when disagreeing}. This resonates with obedience, a dimension of followership that has received limited explicit attention in SE research. Leaders also expect proactive behaviors, as reflected in the subtheme \textbf{taking initiative to drive work forward}. Likewise, behaviors such as \textbf{positively influence the team} and \textbf{give feedback to the leader} can be understood in relation to influence tactics.

Importantly, the value placed on obedience does not imply that leaders expect unquestioning compliance. On the contrary, they also appreciate followers who challenge them when appropriate. This is reflected in the subtheme \textbf{speak up and challenge ideas}, which resonates with constructive resistance and, more specifically, with courageous followership \cite{crossman_conceptualising_2011}. Courageous followership involves, among other things, ``the courage to challenge by giving voice to the discomfort they feel when the behaviours or policies of the leader or group conflict with a personal sense of what is right'' \cite{crossman_conceptualising_2011}. It also encompasses ``the courage to serve a leader by assuming new or additional responsibilities to unburden their leader and serve the organization'' \cite{crossman_conceptualising_2011}.  This latter dimension is reflected in our findings through leaders' appreciation of followers who \textbf{share the leader's burden}. Together, these behaviors suggest that being great to lead involves knowing when to support and commit to a leader's decisions, but also when to question and challenge them.

\begin{tcolorbox}[colback=gray!5!white,colframe=gray!75!black,title=Takeaway Message 1:]
  Being a great software engineer involves many of the qualities valued in great followers, but technical excellence alone is not enough to make someone great to lead.
\end{tcolorbox}

\subsection{What is distinctive about followership in software engineering?}
\label{subsec:LikeOthers}

Many of the behaviors identified in our study are also expected from followers in other fields. In their review of empirical studies on followership, \cite{ribbat_empirical_2024} identify a range of specific behaviors beyond the categories of obedience, proactivity, influence, and resistance discussed in Section \ref{subsec:NotEnough}. These include perspective taking of the leader, courageous communication, helping behavior, and feedback seeking, among many others. Several of these behaviors are also reflected in our findings, albeit sometimes under different labels. But what, if anything, is particular to software engineering?

Our findings suggest that certain behaviors acquire particular relevance in the software engineering context. First, software engineers who are great to lead are expected to act as engineers, notably by \textbf{contributing with the problem investigation and their solutions}. Leaders expect them to \textbf{bring ideas to the table}, \textbf{explore alternative solutions}, \textbf{back up their arguments}, \textbf{solve problems pragmatically}, and \textbf{consider trade-offs}, among other things. In other words, the engineering dimension of their work remains important: being great to lead does not replace the expectation that software engineers contribute actively to technical problem-solving.

Second, dealing with problems and errors is an integral part of SE practice. Indeed, entire knowledge areas are devoted to addressing them, including Software Testing, Software Quality, and Software Security, as recognized in the Software Engineering Body of Knowledge \cite{washizaki_guide_2024}. SE practice also faces pressure caused by estimation errors, poor management, and sometimes even from company' culture \cite{kuutila_what_2021}. Against this backdrop, it is unsurprising that leaders value followers who, when faced with problems and pressure, can \textbf{focus on the problem}, \textbf{do not shy away from the responsibility}, and \textbf{exercise self-control}. 

Third, software engineering work unfolds within a software development lifecycle. Even in iterative development, teams face deadlines and expectations about when work should be completed. Consequently, timing also matters. Leaders expect software engineers to \textbf{act at the right time}: to \textbf{know the time to ask for help}, \textbf{disagree}, \textbf{debate}, or even \textbf{to explore alternatives}. In this sense, leaders value all these behaviors, but being great to lead also involves recognizing when to stop questioning, debating, or exploring alternatives and commit to delivering the agreed work.

\begin{tcolorbox}[colback=gray!5!white,colframe=gray!75!black,title=Takeaway Message 2:]
  Software engineers share many of the behaviors expected from followers in other fields, but the nature of software engineering work gives particular relevance to technical problem-solving, dealing with problems and pressure, and knowing when to act.
\end{tcolorbox}

\subsection{And how do the results impact leadership and team dynamics?}
\label{subsec:impact}

In Section \ref{subsec:leadershipInSE}, we discussed the characteristics and behaviors of great managers of software engineers \cite{kalliamvakou_what_2019}. However, many of these qualities may fall short of their intended outcomes without corresponding behaviors from followers. For instance, a great manager is available and technically knowledgeable, enabling them to support their team members \cite{kalliamvakou_what_2019}. Yet, these qualities may be of limited value if software engineers do not \textbf{openly express their thoughts}, particularly by \textbf{being communicative} about the issues they face and \textbf{seeking help and clarification} when needed. Similarly, how can a great manager clear the path to execution if software engineers are not \textbf{transparent about their work}?

A great manager enables autonomy \cite{kalliamvakou_what_2019}, but granting autonomy alone is unlikely to be fruitful if followers are not prepared to \textbf{carry out work autonomously}. Gren and Ralph \cite{gren_what_2022} reverberates that. A great manager supports experimentation \cite{kalliamvakou_what_2019}, but this does not necessarily translate into exploratory behavior unless software engineers take the initiative to \textbf{explore alternatives}, which may involve \textbf{stepping outside their comfort zones} and \textbf{speaking up and challenging ideas}. A great manager may also invest considerable effort in growing talent \cite{kalliamvakou_what_2019}, but such efforts may fall short if software engineers are unwilling to \textbf{accept help and feedback}.

But how can even a great manager maintain a positive working environment \cite{kalliamvakou_what_2019} if software engineers fail to \textbf{respect others} and \textbf{show empathy} toward their colleagues? This becomes particularly challenging when mistakes occur or pressure mounts, especially if software engineers struggle to \textbf{exercise self-control}, fail to \textbf{focus on the problem}, or \textbf{shy away from responsibility}.

It is important to acknowledge, however, that our participants were all leaders. Their accounts may reflect expectations that favor their own perspectives, including an emphasis on follower behaviors that complement what they perceive to be missing in their teams. For instance, a leader who emphasizes autonomy may be describing a team in which autonomous behavior is lacking. Yet, this may also reflect the leader's own difficulty in creating the conditions for autonomy to emerge. Rather than attributing responsibility to either side, our point is that leadership and followership should not be examined in isolation: the behaviors expected from followers and the conditions created by leaders are interdependent.

\begin{tcolorbox}[colback=gray!5!white,colframe=gray!75!black,title=Takeaway Message 3:]
  The attributes of great managers, while important, are not sufficient on their own. Their effectiveness also depends on how followers engage with, respond to, and contribute to the conditions these managers create.
\end{tcolorbox}

\subsection{What are the implications?}
\label{subsec:implications}

Our findings have implications for \textbf{SE practice}. Leaders can use our findings to make their expectations regarding team members' behaviors more explicit, potentially facilitating coordination. Moreover, previous research has shown that different team members may excel at different leadership behaviors \cite{tabassum_exploring_2024}. A similar pattern may hold for software engineers acting as followers: different individuals may excel at different followership behaviors. Recognizing these differences could help leaders better understand their team members' strengths and compose teams with complementary contributions. Software engineers in non-leadership positions may also benefit from our findings by reflecting on their own behaviors and identifying opportunities for improvement. In particular, our results help articulate the contributions expected of them beyond their engineering capabilities and how these contributions can support their leaders and teams.

Our findings also have implications at the organizational level. Some software companies, such as Google, explicitly promote behaviors such as teamwork, openness to feedback, and knowledge sharing as part of their engineering culture \cite{winters_software_2020}. The presence of behaviors similar to those identified in our study in these companies' cultural guidelines suggests that their perceived importance extends beyond leader-follower relationships to the broader functioning of software teams and organizations. Our findings may help organizations better understand and articulate these expectations when shaping their engineering culture.

Our findings can also inform \textbf{SE education} by broadening discussions of leadership to include followers' roles and contributions. While existing literature recognizes the importance of leadership skills for software engineers \cite{malinen_soft_2025}, as well as competencies such as communication and teamwork \cite{assyne_state_2022}, which are also relevant to followership, other behaviors identified in our study appear to receive less explicit attention. For instance, our findings highlight the importance of learning to \textbf{act at the right time}. This suggests an opportunity for SE education to address not only how future professionals can lead others, but also how they can contribute effectively when working under someone else's leadership.

Finally, our findings have implications for \textbf{SE research}. Leadership represents only one side of the relationship between leaders and team members, yet research in our field has devoted comparatively little explicit attention to followership. Our study contributes to addressing this gap by identifying and characterizing behaviors that software team leaders value in those they lead. In doing so, it provides a starting point for further investigations into followership in SE, including how these behaviors develop, how they manifest across different team contexts, and how they interact with leadership behaviors. Ultimately, understanding what makes someone great to lead may be just as important as understanding what makes someone a great leader.

\section{Limitations}
\label{sec:limitations}

We discuss our limitations in terms of credibility, resonance, usefulness, and transferability, following the ACM SIGSOFT Empirical Standard for Qualitative Surveys (Interview Studies)~\cite{ralph_empirical_2021}. \textbf{Credibility} relates to the extent that rich and multivocal evidence supports the research findings~\cite{ralph_empirical_2021}. We provide a detailed codebook containing all themes, subthemes, and sub-subthemes. We also provide supporting quotations for each of them, keeping a clear chain-of-evidence from raw data to theoretical concepts. In addition, we interviewed only leaders, so our findings characterize what they value, not how followers see their own behavior or whether these behaviors improve team outcomes. Still, we focused on a diverse sample of leaders, giving voice to people with different profiles.

\textbf{Resonance} regards how much the study findings make sense to participants~\cite{ralph_empirical_2021}. We presented our findings to two leaders we had easy access to. One of them participated in the study (P7) and the other did not. Their discussion of the results helped us explore their practical relevance, but did not lead to changes in our interpretations. Although this activity was limited, it gave us confidence that our conclusions are plausible and representative of leaders' experience. Additionally, no followers took part, so we cannot establish whether the findings resonate with those whose behaviors they describe.

\textbf{Usefulness} relates to the extent that the study provides actionable recommendations to practice, research, and education~\cite{ralph_empirical_2021}. As Section \ref{subsec:implications} discusses, our findings may help leaders and followers reflect on their expectations and behaviors, and they might help educators to train the next generation of software engineers to work under someone else's leadership if needed. Our study can also stimulate more incisive research on followership in SE, incorporating followers' perspectives and examining leader--follower interactions could investigate how these expectations are negotiated in practice~\cite{uhl-bien_followership_2014}.

\textbf{Transferability} involves how much the results are potentially applicable to other sites, people, or situations~\cite{ralph_empirical_2021}. We strived for a diverse sample of participants, with different genders, company sizes, and even including leaders of leaders in addition to immediate leaders of software engineers. Our themes may therefore bring together expectations that differ across leadership positions, team sizes, and organizational contexts. Table~\ref{tab:participants} provides contextual information for readers to assess the applicability of our findings to other settings. Additionally, our findings map to existing followership research, which also suggests high transferability. Moreover, our analysis characterizes patterns of meaning rather than their prevalence or importance, and we make no claims about how common these behaviors are or which are better suited for a specific team. We do not consider this a weakness, as leaders and followers can assess from a repertoire of behaviors to decide the appropriate ones for their concrete situations.

\section{Conclusion}
\label{sec:conclusion}

This study investigated what makes a software engineer great to lead from the perspective of software team leaders. Based on 21 interviews analyzed through inductive and reflexive thematic analysis, we developed four themes that show that being a great follower extends beyond carrying out technical tasks. Together, these themes characterize how engineers take responsibility for their work, contribute to collective efforts, respond to difficulties, and connect their decisions to broader organizational goals.

Leaders emphasized that being great to lead is expressed through how engineers navigate everyday work and relationships, contributing to both individual work and collective goals. 
By making these expectations explicit, this study brings attention to the role of followers in SE teams. The findings offer a basis for software engineers to reflect on their contributions as followers and help leaders communicate and discuss their expectations more clearly with their teams. They also offer a starting point for SE education to address not only how professionals lead, but also how they contribute when they are led. Future work can extend this perspective by investigating followers' own experiences and examining how leadership and followership behaviors interact in everyday SE practice to shape delivery and effective goal attainment.

\section{Artifacts Availability}
\label{sec:artifacts}
Artifacts and data are available in an online repository \cite{anonymous_supplementary_2026}. 

\section{Acknowledgments}

We used TurboScribe\footnote{\texttt{https://turboscribe.ai}} to transcribe the interview recordings, which were then manually reviewed. ChatGPT-5.6 Sol\footnote{\texttt{https://chatgpt.com}} was used to assist (i) in the creation of the Figure \ref{fig:compacto} and (2) with the translation of quotations into English, and text refinement. The authors reviewed the resulting content and remain responsible for data collection, analysis, interpretation, and presentation of the findings.

\bibliographystyle{IEEEtran}
\bibliography{references}

\end{document}